\documentclass[preprint,aps,prd,nofootinbib,superscriptaddress,12pt]{revtex4-2}
\usepackage[T1]{fontenc}
\usepackage{iftex}
\ifPDFTeX\usepackage[utf8]{inputenc}\fi
\usepackage{amsmath,amssymb,amsfonts,bm,slashed}
\usepackage{graphicx}
\graphicspath{{figures/}}
\usepackage[unicode,hidelinks]{hyperref}
\hypersetup{pdftitle={The transverse-vector twist-three quark TMD $k_\perp^\mu f^\perp$ at next-to-leading order},
  pdfauthor={Zhe Xu, An-Ping Chen}}
\allowdisplaybreaks[2]
\newcommand{\dd}{\mathrm d}

\begin{document}

\title{\boldmath The transverse-vector twist-three quark TMD $k_\perp^\mu f^\perp$ at next-to-leading order}
\author{Zhe Xu}
\affiliation{School of Physics, Jiangxi Normal University, Nanchang 330022, China}
\author{An-Ping Chen}
\email{chenanping@jxnu.edu.cn}
\affiliation{School of Physics, Jiangxi Normal University, Nanchang 330022, China}
\affiliation{Jiangxi Provincial Key Laboratory of Advanced Electronic Materials and Devices, Nanchang 330022, China}

\begin{abstract}
We calculate the transverse-vector twist-three quark TMD
$k_\perp^\mu f^\perp(x,k_T)$ through $O(\alpha_s^2)$ for a
massless quark target. Since the first nonzero contribution appears
at $O(\alpha_s)$, this calculation gives its next-to-leading-order
correction. We use dimensional regularization for ultraviolet and
infrared divergences and the exponential regulator for rapidity
divergences. The real-virtual and double-real contributions are
evaluated in impact-parameter space. Using the QCD equation of motion and the
known evolution equations for twist-two and twist-three TMD distributions,
we derive the one-loop evolution equation for the two-parton
distribution and identify its mixing with twist-two and three-parton
correlators. After combining soft subtraction, coupling
renormalization, and operator renormalization, a residual double
pole remains at the endpoint. Its origin and its relation to the
special rapidity divergence of the three-parton zeroth moment
require further study.
\end{abstract}

\maketitle
\clearpage

\section{Introduction}
\label{sec:introduction}
Transverse-momentum-dependent (TMD) parton distributions \cite{Ji:2004wu,Ji:2004xq} describe the longitudinal and transverse momentum structure of hadrons and their spin-dependent correlations. They enter the description of transverse-momentum spectra and angular distributions in hard scattering processes. The theoretical framework and phenomenological applications of TMD factorization are reviewed in Refs.~\cite{Collins:2011zzd,Boussarie:2023izj}. Perturbative calculations determine the short-distance behavior of TMD distributions and provide the coefficients for matching them onto collinear parton distributions.

At leading twist (twist-two), TMD factorization has been established for several processes, including semi-inclusive deep-inelastic scattering (SIDIS) \cite{Ji:2004wu,Collins:2004nx}, Drell--Yan (DY) production \cite{Collins:1984kg,Ji:2004xq}, and electron--positron annihilation \cite{Collins:2011zzd}. Twist-two TMD distributions have been extensively studied. When defined with lightlike gauge links, they contain both ultraviolet (UV) and rapidity divergences. While UV divergences can be regulated by dimensional regularization in $d=4-2\epsilon$ dimensions, rapidity divergences require an additional regulator.

Several prescriptions for regulating rapidity divergences have been proposed. In Refs.~\cite{Collins:1981uw,Ji:2004wu,Ji:2004xq}, off-light-cone gauge links are introduced in the definitions of TMD distributions. In Ref.~\cite{Collins:2011zzd}, rapidity divergences are removed by a soft subtraction involving gauge links along both lightlike and non-lightlike directions. Different versions of the analytic regulator have been used in Refs.~\cite{Becher:2010tm,Becher:2011dz,Chiu:2011qc,Chiu:2012ir}. The $\delta$ regulator, which introduces finite imaginary parts into certain propagator denominators, has been employed in Refs.~\cite{Echevarria:2011epo,Echevarria:2012js,Deng:2022gzi}. The exponential regulator was proposed in Ref.~\cite{Li:2016axz}. A detailed discussion of these rapidity regularization schemes can be found in Refs.~\cite{Boussarie:2023izj,Ebert:2019okf}.

Using the analytic, $\delta$, and exponential regulators, the perturbative matching coefficients for quark and gluon TMD parton distribution functions (PDFs) and fragmentation functions (FFs) have been calculated up to next-to-next-to-leading order (NNLO) \cite{Gehrmann:2012ze,Gehrmann:2014yya,Echevarria:2016scs,Luo:2019hmp,Luo:2019bmw}. With the exponential regulator, these calculations have been extended to next-to-next-to-next-to-leading order ($\mathrm{N^3LO}$) \cite{Luo:2019szz,Luo:2020epw,Ebert:2020yqt,Ebert:2020qef}.

The theoretical framework for twist-three TMD factorization is less developed than that for twist-two. A tree-level factorization formalism for SIDIS in terms of twist-two and twist-three TMD distributions was developed in Refs.~\cite{Mulders:1995dh,Boer:2003cm,Bacchetta:2004zf,Bacchetta:2006tn}. Related analyses were carried out for electron--positron annihilation \cite{Boer:1997mf} and DY production \cite{Lu:2011th}. Studies beyond tree level include Refs.~\cite{Bacchetta:2008xw,Chen:2016hgw,Bacchetta:2019qkv}. The matching between TMD and collinear factorization in the intermediate transverse-momentum region was investigated at twist-three in Refs.~\cite{Bacchetta:2008xw,Bacchetta:2019qkv}. Ref.~\cite{Chen:2016hgw} calculated an unpolarized twist-three TMD PDF at $O(\alpha_s)$ and derived its Collins--Soper evolution equation, regulating rapidity divergences with off-light-cone gauge links.

Twist-three TMD factorization has also been developed beyond tree level. Factorization formulas have been derived using the background-field method \cite{Vladimirov:2021hdn}, soft-collinear effective theory (SCET) \cite{Ebert:2021jhy}, and the Collins-Soper-Sterman (CSS) formalism \cite{Gamberg:2022lju}. The renormalization-group (RG) and Collins--Soper evolution equations for twist-three TMD distributions have been studied in Refs.~\cite{Vladimirov:2021hdn,Rodini:2022wki,Rodini:2023plb,Liu:2024yee}.

Explicit higher-order calculations of twist-three TMD PDFs are still limited. They are needed to test twist-three TMD factorization beyond the orders studied so far, improve predictions for observables with subleading-power contributions at small transverse momentum, and clarify the matching to collinear factorization in the intermediate transverse-momentum region. In this paper, we calculate the unpolarized twist-three TMD PDF $k_\perp^\mu f^\perp(x,k_T)$ through $O(\alpha_s^2)$. For a quark target, its first nonzero contribution appears at $O(\alpha_s)$ and was calculated in Ref.~\cite{Chen:2016hgw} using off-light-cone gauge links. The $O(\alpha_s^2)$ term considered here is therefore the NLO correction. We use the exponential regulator and apply integration-by-parts (IBP) reduction and differential equations to the loop and phase-space integrals, following the methods used in higher-order twist-two TMD calculations \cite{Luo:2019hmp,Luo:2019bmw,Luo:2019szz,Luo:2020epw,Ebert:2020yqt,Ebert:2020qef}. For operator renormalization, we derive the RG evolution equation for $k_\perp^\mu f^\perp$ from the evolution equations for the twist-two quark and twist-three quark--gluon--quark TMD distributions, using the QCD equation of motion (EOM).

The paper is organized as follows. Section~\ref{sec:definitions} gives the TMD PDF definitions, their Fourier transforms, and the EOM relations. Section~\ref{sec:calculation} presents the real-virtual and double-real contributions and their asymptotic expansions. Section~\ref{sec:subtraction} derives the RG evolution equation for the two-parton twist-three TMD PDF and discusses its subtraction and renormalization. The conclusions are given in Sec.~\ref{sec:conclusions}, and Appendix~\ref{app:coefficients} collects the asymptotic coefficients of the bare results.

\section{Definitions and conventions}\label{sec:definitions}

We use light-cone coordinates
\begin{equation}
 a^\mu=(a^+,a^-,a_\perp),\qquad
 a^\pm=\frac{a^0\pm a^3}{\sqrt2},\qquad
 a^2=2a^+a^- -a_T^2,
 \label{eq:lightcone}
\end{equation}
with $g^{+-}=1$, $g^{ij}=-\delta^{ij}$, and
$a_T^2=-a_\perp^2$. We introduce two lightlike vectors,
$n^\mu=(0,1,0_\perp)$ and $l^\mu=(1,0,0_\perp)$, satisfying
$n\cdot l=1$. In the collinear approximation, the target momentum
is given by $p^\mu=p^+l^\mu$, which is also the exact momentum of
the massless quark target in our perturbative calculation.
In dimensional regularization, we have
\begin{equation}
 d_T=d-2=2-2\epsilon,\qquad
 g_\perp^{\mu\nu}=g^{\mu\nu}-n^\mu l^\nu-l^\mu n^\nu.
\end{equation}
The transverse antisymmetric tensor in four dimensions is defined as
$\epsilon_\perp^{\mu\nu}=\epsilon^{\alpha\beta\mu\nu}l_\alpha n_\beta$.
The corresponding projector in $d$ dimensions will be specified below.
Throughout this paper, we use $a_s=\alpha_s/(4\pi)$,
$C_F=(N_c^2-1)/(2N_c)$, $C_A=N_c$, and $T_F=1/2$.

For an unpolarized hadron $h_A$, the unsubtracted two-quark
correlator is defined as
\begin{equation}
 \Phi_{ij}(x,k_T)=
 \left.\int\frac{\dd\xi^-\dd^{d_T}\xi_\perp}{(2\pi)^{d-1}}
 e^{-ik\cdot\xi}
 \langle h_A|\bar\psi_j(\xi)\mathcal L_n^\dagger(\xi)
 \mathcal L_n(0)\psi_i(0)|h_A\rangle\right|_{\xi^+=0},
 \label{eq:two-quark}
\end{equation}
where $k^+=xp^+$. The future-pointing Wilson line is given by
\begin{equation}
 \mathcal L_n(z)=P\exp\left[-ig_s\int_0^\infty\dd\lambda\,
 n\cdot A(z+\lambda n)\right],
 \label{eq:wilson-line}
\end{equation}
where $P$ denotes path ordering, $A_\mu=A_\mu^aT^a$, and
$D_\mu=\partial_\mu+ig_sA_\mu$. Transverse gauge links at
light-cone infinity are implicit in the gauge-invariant
definition~\cite{Ji:2002aa,Belitsky:2002sm}. With the boundary
conditions adopted in our Feynman-gauge calculation, these links
do not contribute.

For an unpolarized hadron, the two-quark correlator can be
parametrized up to twist-three as~\cite{Mulders:1995dh,Boer:2003cm,Bacchetta:2006tn,Chen:2016hgw}
\begin{equation}
\begin{aligned}
 \Phi(x,k_T)=\frac12\Bigg\{&
 f_1\gamma^-+h_1^\perp\sigma^{\alpha-}\frac{k_{\perp\alpha}}{M_A}
 +\frac{M_A}{p^+}\bigg[
 e+\frac{f^\perp}{M_A}\gamma\cdot k_\perp+h\sigma^{-+}
 \\[-2pt]
 &\hspace{23mm}-\frac{g^\perp}{M_A}
 \epsilon_\perp^{\alpha\beta}\gamma_\alpha\gamma_5k_{\perp\beta}
 \bigg]\Bigg\}+\text{higher twist},
\end{aligned}
\label{eq:qq-decomposition}
\end{equation}
where $\sigma^{\mu\nu}=i[\gamma^\mu,\gamma^\nu]/2$,
$M_A$ is the hadron mass, and all scalar distributions depend
on $(x,k_T)$. Among these distributions, $f_1$ and $h_1^\perp$
are of twist-two, while $e$, $h$, $f^\perp$, and $g^\perp$
are of twist-three. In this work, we are concerned with $f_1$
and $f^\perp$, which are obtained from the following projections:
\begin{equation}
 \frac12\operatorname{Tr}(\Phi\gamma^+)=f_1,\qquad
 \frac12\operatorname{Tr}(\Phi\gamma_\perp^\mu)
 =\frac{k_\perp^\mu}{p^+}f^\perp.
 \label{eq:qq-trace}
\end{equation}

We also introduce the quark-gluon-quark correlator
\begin{align}
 \Phi_{F,ij}^\mu(x_1,x_2,k_{3T})={}&ig_s
 \int\frac{\dd\eta}{2\pi}
 \frac{\dd\xi^-\dd^{d_T}\xi_\perp}{(2\pi)^{d-1}}
 e^{-ik_3\cdot\xi+i\eta x_2p^+}\nonumber\\
 &\times\left.\langle h_A|\bar\psi_j(\xi)
 \mathcal L_n^\dagger(\xi)\mathcal L_n(\eta n)
 G^{+\mu}(\eta n)\mathcal L_n^\dagger(\eta n)
 \mathcal L_n(0)\psi_i(0)|h_A\rangle\right|_{\xi^+=0},
 \label{eq:qgq-decomposition}
\end{align}
where $k_3^+=x_3p^+$, $x_3=x_1+x_2$, and
$G^{+\mu}=G_a^{+\mu}T^a$. The combination of three-parton
TMD distributions entering the EOM relation is
defined as~\cite{Liu:2024yee}
\begin{equation}
 \frac1{2x_3}\operatorname{Tr}
 \left[\Phi_{F\nu}(g_\perp^{\mu\nu}
 +i\epsilon_\perp^{\mu\nu}\gamma_5)\gamma^+\right]
 =k_{3\perp}^\mu(f_F^\perp-ig_F^\perp).
 \label{eq:qgq-trace}
\end{equation}
This parametrization is given in four dimensions. For the
calculation in $d$ dimensions, we use the transverse Clifford
product specified in Eq.~\eqref{eq:projector}.

Using the QCD equation of motion, one obtains the following
relation between the two-quark and quark-gluon-quark
TMD distributions~\cite{Bacchetta:2006tn,Chen:2016hgw,Rodini:2022wki}:
\begin{align}
 k_\perp^\mu f^\perp(x,k_T)
 ={}&\frac{k_\perp^\mu}{x}f_1(x,k_T)\nonumber\\
 &-\operatorname{Re}\int_{-\infty}^{\infty}
 \frac{\dd x_2}{x_2-i0}\,k_\perp^\mu
 (f_F^\perp-ig_F^\perp)(x-x_2,x_2,k_T).
 \label{eq:EOM}
\end{align}
The pole prescription is determined by the future-pointing
Wilson line in Eq.~\eqref{eq:wilson-line} and the Fourier phases
in Eq.~\eqref{eq:qgq-decomposition}. The integration over $x_2$
is restricted by the support of the three-parton distributions.
In the following, we present the partonic results in the quark
region $0<x<1$, including the distributional contributions at $x=1$.

It is convenient to perform the calculation in impact-parameter
space. For a scalar TMD distribution, the Fourier transform is
defined as
\begin{equation}
 \widetilde f(x,b_T)=\int\dd^{d_T}k_\perp\,
 e^{ik_\perp\cdot b_\perp}f(x,k_T),\qquad
 b_T^2=-b_\perp^2,
 \label{eq:fourier-definition}
\end{equation}
with $k_\perp\cdot b_\perp=-\mathbf k_T\cdot\mathbf b_T$.
Introducing the transverse derivative
\begin{equation}
 \widetilde f^{(1)}(x,b_T)
 =-\frac{2}{M_A^2}\frac{\partial\widetilde f(x,b_T)}{\partial b_T^2},
 \label{eq:derivative-definition}
\end{equation}
we obtain
\begin{equation}
 \int\dd^{d_T}k_\perp\,e^{ik_\perp\cdot b_\perp}
 k_\perp^\mu f(x,k_T)
 =-iM_A^2b_\perp^\mu\widetilde f^{(1)}(x,b_T).
 \label{eq:vector-fourier}
\end{equation}
The EOM relation in Eq.~\eqref{eq:EOM} can then be written in
$b$ space as
\begin{align}
 \widetilde f^{\perp(1)}(x,b_T)
 ={}&\frac{\widetilde f_1^{(1)}(x,b_T)}{x}\nonumber\\
 &-\operatorname{Re}\int_{-\infty}^{\infty}
 \frac{\dd x_2}{x_2-i0}
 (\widetilde f_F^{\perp(1)}-i\widetilde g_F^{\perp(1)})
 (x-x_2,x_2,b_T).
 \label{eq:EOM-b}
\end{align}
The integral over $x_2$ in Eq.~\eqref{eq:EOM-b} is the zeroth
moment of the three-parton TMD distribution. The factor
$1/(x_2-i0)$ can generate a rapidity divergence at $x_2=0$.
Ref.~\cite{Chen:2016hgw} regulates the light-cone singularities
with off-light-cone Wilson lines, while Ref.~\cite{Rodini:2022wki}
uses the $\delta$ regulator and introduces an additional
subtraction to define the physical zeroth moment. Regularizing
the integral and subtracting this rapidity divergence are
therefore distinct steps.

In our calculation, we retain the exponential regulator in the
three-parton TMD distribution while integrating over $x_2$, and
perform the asymptotic expansion in $\tau$ only after the
integration. The leading-power soft subtraction and UV
renormalization are carried out in Sec.~\ref{sec:subtraction}.
The additional subtraction associated with the special rapidity
divergence of the zeroth moment is not included here.

\section{Perturbative calculation and master integrals}
\label{sec:calculation}

\subsection{Leading-order contribution}

\begin{figure}[htbp]
 \centering
 \includegraphics[width=\textwidth]{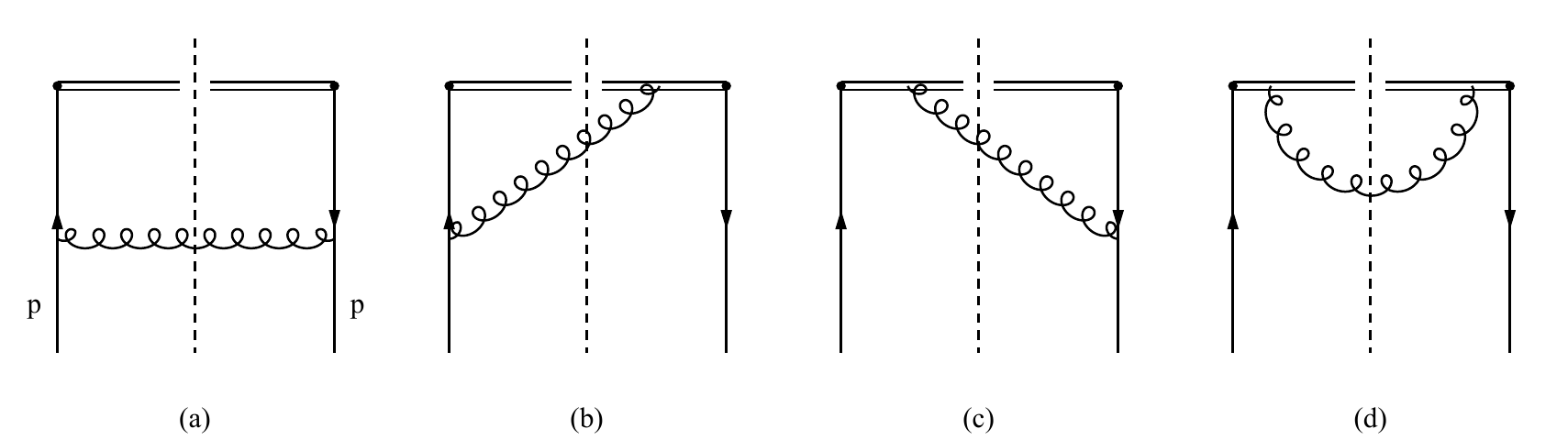}
 \caption{Single-real LO contributions to
 $\tilde f^{\perp(1)}$. Filled dots denote operator insertions.}
 \label{fig:lo-cut}
\end{figure}

We calculate $k_\perp^\mu f^\perp(x,k_T)$ with a massless quark target in place of the hadron $h_A$. The contribution without real emission is proportional to $\delta^{(d_T)}(k_\perp)$ and vanishes after multiplication by $k_\perp^\mu$. The first nonzero contribution to $\tilde f^{\perp(1)}(x,b_T)$ comes from single-gluon emission at $O(\alpha_s)$; we refer to it as the leading-order (LO) contribution. The corresponding cut diagrams are shown in Fig.~\ref{fig:lo-cut}.
To regulate rapidity divergences, we introduce an exponential factor into the phase-space measure for real gluon emission~\cite{Li:2016axz,Liu:2024yee},
\begin{equation}
 \int\frac{\dd^d k}{(2\pi)^d}(2\pi)\delta_+(k^2)
 \quad\longrightarrow\quad
 \int\frac{\dd^d k}{(2\pi)^d}(2\pi)\delta_+(k^2)
 e^{-b_0\tau(k^++k^-)},
 \qquad b_0=2e^{-\gamma_E},
 \label{eq:exponential-regulator}
\end{equation}
where $k$ is the emitted-gluon momentum and
$\delta_+(k^2)=\theta(k^0)\delta(k^2)$. We perform the asymptotic expansion in $\tau$ after integration and retain the logarithmic terms in $\tau$.

For $0<x<1$, we obtain
\begin{align}
 \left.k_\perp^\mu f^{\perp}(x,k_T)\right|_{\rm LO}
 ={}&\frac{\alpha_s C_F}{2\pi^2}
 (\pi\mu^2 e^{\gamma_E})^\epsilon
 \frac{k_\perp^\mu}{k_T^2}
 \frac{x+\epsilon(1-x)}{1-x}
 \nonumber\\
 &\times\exp\left[-b_0\tau
 \left((1-x)p^++\frac{k_T^2}{2(1-x)p^+}\right)\right].
 \label{eq:tree-real-momentum}
\end{align}
In the $\overline{\mathrm{MS}}$ scheme, each power of $\alpha_s=g_s^2/(4\pi)$ is accompanied by the factor $[\mu^2 e^{\gamma_E}/(4\pi)]^\epsilon$. In the limit $\tau\to0$ at fixed $p^+$, the factor $e^{-b_0\tau(1-x)p^+}$ can be set to unity at leading power in $\tau$ throughout $0\leq x\leq1$. The exponential factor involving $k_T^2$ must, however, be retained to regulate the singularity at $x=1$.

To obtain the LO result in $b$ space, we use the integral
\begin{align}
 \int\dd^{d_T}k_\perp\,e^{ik_\perp\cdot b_\perp}
             \frac{k_\perp^\mu}{k_T^2}e^{-Ak_T^2}
 &=-\frac{i\pi^{1-\epsilon}b_\perp^\mu}{2}
 \left(\frac{b_T^2}{4}\right)^{\epsilon-1}
 \left[\Gamma(1-\epsilon)
       -\Gamma\left(1-\epsilon,\frac{b_T^2}{4A}\right)\right],
 \label{eq:gaussian-vector-transform}
\end{align}
where $A>0$ and $\Gamma(a,z)$ denotes the upper incomplete gamma function. Substituting $A=b_0\tau/[2(1-x)p^+]$, we obtain
\begin{align}
 \left.\tilde f^{\perp(1)}(x,b_T)\right|_{\rm LO}
 ={}&\frac{\alpha_s C_F}{\pi b_T^2 M_A^2}
 e^{\gamma_E\epsilon}
 \left(\frac{\mu^2b_T^2}{4}\right)^\epsilon
 \frac{1-(1-\epsilon)(1-x)}{1-x}
 \nonumber\\
 &\times e^{-b_0\tau p^+(1-x)}
 \left[\Gamma(1-\epsilon)-\Gamma\left(1-\epsilon,
 \frac{b_T^2p^+(1-x)}{2b_0\tau}\right)\right].
 \label{eq:tree-real-bspace}
\end{align}
The singularity at $x=1$ requires the asymptotic expansion in $\tau$ to be understood in the distributional sense. Taking $\tau\to0$ at fixed $x<1$ would miss the contribution at $x=1$. We therefore expand in $\tau$ at fixed $\epsilon$ before expanding in $\epsilon$. At leading power in $\tau$, the result is
\begin{align}
 \left.\tilde f^{\perp(1)}(x,b_T)\right|_{\rm LO}
 =\frac{\alpha_s C_F}{\pi b_T^2 M_A^2}
 \left[\left(\frac{1}{1-x}\right)_+-1
       +L_\tau\delta(1-x)\right]+O(\epsilon),
 \label{eq:tree-real-endpoint}
\end{align}
where
\begin{equation}
 L_\tau=\gamma_E+\ln\frac{b_T^2p^+}{2b_0\tau}.
 \label{eq:lo-rapidity-logarithm}
\end{equation}
The plus distribution is defined on the interval $[0,1]$ by
\begin{equation}
 \int_0^1\dd u\,\left[\frac{\ln^n u}{u}\right]_+\varphi(u)
 =\int_0^1\dd u\,\frac{\ln^n u}{u}
       [\varphi(u)-\varphi(0)].
 \label{eq:plus-distribution-definition}
\end{equation}
Equation~\eqref{eq:tree-real-endpoint} shows that $\tilde f^{\perp(1)}$ already contains a rapidity divergence at LO. Since the LO result enters the NLO subtraction terms, its higher-order terms in the $\epsilon$ expansion of Eq.~\eqref{eq:tree-real-bspace} are also needed: when multiplied by poles in $\epsilon$, they contribute to the finite NLO result.

\subsection{Real-virtual channel}

\begin{figure}[htbp]
 \centering
 \includegraphics[width=\textwidth]{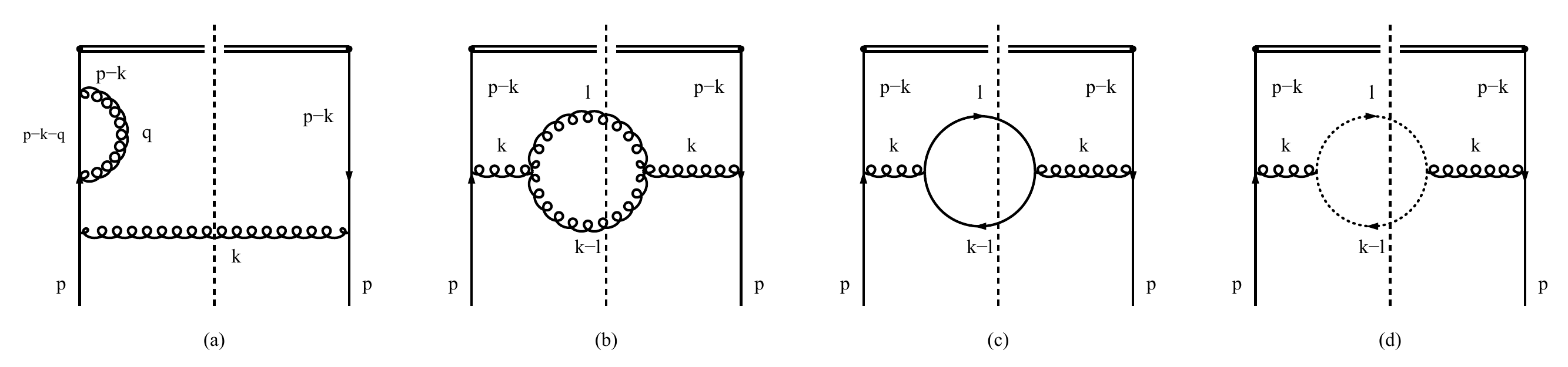}
 \caption{Representative NLO cut diagrams: (a) a virtual correction
 to single-real emission, (b) a two-gluon state, (c) a
 quark--antiquark state, and (d) a ghost--antighost state in the
 covariant-gauge calculation. }
 \label{fig:nlo-examples}
\end{figure}

Representative NLO cut diagrams are shown in Fig.~\ref{fig:nlo-examples}. Diagram (a) contributes to the real-virtual channel, and diagrams (b)-(d) to the double-real channels. In Feynman gauge, the ghost contribution is included in the gluonic double-real channel.
For the real-virtual (VR) contributions, let $k$ and $q$ denote the emitted-gluon momentum and loop momentum, respectively. The emitted gluon and the measured quark have equal and opposite transverse momenta. We evaluate the loop integrals in $d=4-2\epsilon$ dimensions and introduce the exponential regulator in the emitted-gluon phase-space integral. Integration-by-parts (IBP) identities~\cite{Chetyrkin:1981qh,Laporta:2000dsw} reduce the loop integrals to master integrals.

After dropping scaleless integrals in dimensional regularization, we are left with six master integrals. The propagator denominators are defined as
\begin{align}
 D_1&=n\cdot q,&D_2&=q^2,&D_3&=n\cdot(q+k),\nonumber\\
 D_4&=(q+k)^2,&D_5&=(q+p)^2,&D_6&=(q-k)^2,\nonumber\\
 D_7&=(q-p)^2,&D_8&=(q+k-p)^2,&D_9&=(q+p-k)^2.
\end{align}
The quadratic denominators carry the usual Feynman prescription, while the prescriptions for the linear denominators are determined by the corresponding Wilson lines. With $\int_q=\int\dd^dq/(2\pi)^d$, the master integrals are given by
\begin{equation}
\begin{array}{lll}
 I_1=\displaystyle\int_q{1\over D_6D_7},&
 I_2=\displaystyle\int_q{1\over D_4D_5},&
 I_3=\displaystyle\int_q{1\over D_2D_9},\\[5pt]
 I_4=\displaystyle\int_q{1\over D_2D_8},&
 I_5=\displaystyle\int_q{1\over D_2D_3D_4D_5},&
 I_6=\displaystyle\int_q{1\over D_1D_2D_5D_9}.
\end{array}
\label{eq:vr-basis}
\end{equation}
A shift of the loop momentum gives $I_1=I_2=I_3=I_4$. We keep their separate labels in the IBP reduction. The master integrals are
\begin{align}
 I_{1,2,3,4}&={i\over(4\pi)^{2-\epsilon}}(2p\cdot k)^{-\epsilon}
 {\Gamma(\epsilon)\Gamma(1-\epsilon)^2\over\Gamma(2-2\epsilon)},
 \label{eq:vr-bubble-result}\\
 I_5&={i(2p\cdot k)^{-1-\epsilon}\over(4\pi)^{2-\epsilon}(n\cdot k)}
 {\Gamma(1+\epsilon)\Gamma(-\epsilon)^2
       \over\epsilon\Gamma(-2\epsilon)}
 {}_2F_1(1,-\epsilon;1-\epsilon;1/(1-x)),\\
 I_6&={-i(2p\cdot k)^{-1-\epsilon}\over(4\pi)^{2-\epsilon}p^+}
 {\Gamma(1+\epsilon)\Gamma(-\epsilon)^2
       \over\epsilon\Gamma(-2\epsilon)}
 {}_2F_1(1,-\epsilon;1-\epsilon;1-x).
 \label{eq:vr-eikonal-results}
\end{align}
After the loop integration, the result depends on $x$ and $k_T^2$. We then include the exponential regulator and expand asymptotically in $\tau$ at fixed $\epsilon$. Whether dimensional regularization controls the singularity at $x=1$ depends on the power of $1-x$ in the integrand. For terms with rapidity divergences, the exponential regulator must be kept in the endpoint expansion. For a positive dimensionless parameter $\rho$, one has~\cite{Luo:2019hmp}
\begin{equation}\label{eq:tau-expand}
 \frac{e^{-\rho/(1-x)}}{1-x}
 =-(\ln\rho+\gamma_E)\delta(1-x)
  +\left[\frac1{1-x}\right]_+ +O(\rho),
 \qquad \rho\to0^+.
\end{equation}
This expansion is understood in the distributional sense. Any additional factors, such as $(1-x)^{a\epsilon}$, must be retained in the asymptotic expansion.

\subsection{Double-real channel}

For the double-real (RR) contributions, let $\ell$ and $k-\ell$ be the two cut momenta, with total momentum $k$. The exponential regulator depends on the sum of the energies of the emitted particles and hence only on $k$. The phase-space measure at finite $\tau$ is therefore
\begin{align}\label{eq:RR-phase-space}
 \int \frac{\dd^dk}{(2\pi)^d}\frac{\dd^d\ell}{(2\pi)^d}
 (2\pi)\delta_+(\ell^2)(2\pi)\delta_+((k-\ell)^2)
 e^{-b_0\tau(k^++k^-)}.
\end{align}
We first integrate over the relative momentum using reverse
unitarity~\cite{Anastasiou:2002yz,Anastasiou:2002qz,Anastasiou:2003yy}
and reduce the resulting integrals with integration-by-parts
identities. The two on-shell conditions are treated as cut
propagators throughout. The seven master integrals (MIs) are
\begin{equation}
 M_i=\int\dd^d\ell\,
 \delta_+(\ell^2)\delta_+((k-\ell)^2)
 \begin{cases}
 1, & i=1,\\[3pt]
 \displaystyle\frac{1}{n\cdot\ell-n\cdot p}, & i=2,\\[7pt]
 \displaystyle\frac{1}{n\cdot(k-\ell)\,p\cdot(k-\ell)}, & i=3,\\[7pt]
 \displaystyle\frac{1}{p\cdot\ell\,(n\cdot\ell-n\cdot p)}, & i=4,\\[7pt]
 \displaystyle\frac{1}{p\cdot\ell\,n\cdot(k-\ell)}, & i=5,\\[7pt]
 \displaystyle\frac{1}{n\cdot\ell\,p\cdot(k-\ell)}, & i=6,\\[7pt]
 \displaystyle\frac{1}{p\cdot\ell\,n\cdot\ell}, & i=7.
 \end{cases}
 \label{eq:rr-basis}
\end{equation}
We introduce the longitudinal and invariant-mass variables
\begin{equation}
 1-x=\frac{n\cdot k}{n\cdot p},\qquad
 y=1-\frac{k^2\,n\cdot p}{2(p\cdot k)(n\cdot k)}.
 \label{eq:rr-variables}
\end{equation}
In the physical two-particle phase space, $0<y<1$. The first
master integral is the two-body phase-space volume,
\begin{equation}
 M_1=\frac{\pi^{1-\epsilon}\Gamma(1-\epsilon)}
 {2\Gamma(2-2\epsilon)}(k^2)^{-\epsilon}.
 \label{eq:two-body-volume}
\end{equation}
The other master integrals can be expressed in terms of $M_1$:
\begin{align}
 M_2&=-\frac{M_1}{n\cdot p}
 {}_2F_1(1,1-\epsilon;2-2\epsilon;1-x),\nonumber\\
 M_3=M_7&=-\frac{2(1-2\epsilon)M_1}{
 \epsilon(p\cdot k)(n\cdot k)}
 {}_2F_1(1,1;1-\epsilon;y),\nonumber\\
 M_4&=\frac{(1-2\epsilon)M_1}{\epsilon(p\cdot k)(n\cdot p)}
 F_1(1;1,-\epsilon;1-2\epsilon;(1-x)(1-y),1-x),\nonumber\\
 M_5=M_6&=-\frac{2(1-2\epsilon)M_1}{
 \epsilon(p\cdot k)(n\cdot k)}
 {}_2F_1(1,1;1-\epsilon;1-y).
 \label{eq:rr-seven-values}
\end{align}
Here $F_1(a;b,b';c;z,z')$ denotes the Appell function. The
relations $M_3=M_7$ and $M_5=M_6$ follow from the symmetry under
interchange of the two cut momenta.

Our master integrals agree with those in Ref.~\cite{Luo:2019hmp},
except for $M_4$, which corresponds to the function $F_3$ in
Eq.~(3.21) of that reference. In Ref.~\cite{Luo:2019hmp}, $F_3$
is obtained by solving
a differential equation order by order in $\epsilon$ and expressing
the solution in terms of Goncharov multiple polylogarithms (GPLs).
Using our result in their basis $(F_1,F_2,F_3)$, we find that
$F_3$ satisfies the following differential equation:
\begin{align}
 \frac{\partial F_3}{\partial y}=\epsilon\bigg[
 &\left({1\over1-y}-{1\over y}\right)F_1
 -\left({1\over1-y}+{1\over y}\right)F_2\nonumber\\
 &+\left({1\over y}-{1\over1-y}
 +{2(1-x)\over xy-x-y}\right)F_3\bigg].
 \label{eq:corrected-de}
\end{align}
The sign of the last rational term differs from that in the
published Eq.~(3.26) of Ref.~\cite{Luo:2019hmp}, which may be a
typographical error. We also find that the factor $(k^2)^{\epsilon}$
is absent from the expression for $w_2$ in Eq.~(3.23) of that
reference.

The remaining integration in Eq.~\eqref{eq:RR-phase-space}
is over the total momentum $k$. The longitudinal momentum
constraint fixes $k^+=(1-x)p^+$, and the variables defined
in Eq.~\eqref{eq:rr-variables} give
\begin{equation}
 k^-=\frac{k_T^2}{2(1-x)p^+y},\qquad
 k^2=\frac{1-y}{y}k_T^2.
\end{equation}
Changing variables from $k^-$ to $y$ reverses the integration
limits. The resulting measure is
\begin{equation}
 \int_{k_T^2/[2(1-x)p^+]}^\infty\dd k^-
 =\frac{k_T^2}{2(1-x)p^+}\int_0^1\frac{\dd y}{y^2}.
 \label{eq:k-}
\end{equation}
In terms of these variables, the exponential regulator becomes
\begin{equation}
 e^{-b_0\tau(k^++k^-)}
 =\exp\left[-\frac{b_0\tau k_T^2}{2y(1-x)p^+}
             -b_0\tau(1-x)p^+\right].
\end{equation}
At fixed nonzero $k_T^2$, this factor suppresses the overlapping
endpoint region $y\to0$ and $x\to1$. Whether the regulator is
needed at a particular endpoint depends on the full integrand
at fixed $\epsilon$, including the powers from the master
integrals and the phase-space Jacobian.

The asymptotic expansion near the corner $y=0$, $x=1$ can
be illustrated with a positive dimensionless parameter $\rho$.
On the unit square, one has \cite{Luo:2019hmp}
 \begin{align}\label{eq:tau-epsilon-expand}
 \frac{e^{-\rho/[y(1-x)]}}{y(1-x)}
 ={}&\left[\frac12(\ln\rho+\gamma_E)^2
          +\frac{\pi^2}{12}\right]\delta(1-x)\delta(y)
 \nonumber\\
 &+\left[\frac1{1-x}\right]_+\left[\frac1y\right]_+
 \nonumber\\
 &+\left\{\left[\frac{\ln y}{y}\right]_+
       -(\ln\rho+\gamma_E)\left[\frac1y\right]_+\right\}\delta(1-x)
 \nonumber\\
 &+\left\{\left[\frac{\ln(1-x)}{1-x}\right]_+
       -(\ln\rho+\gamma_E)\left[\frac1{1-x}\right]_+\right\}\delta(y)
 +O(\rho).
\end{align}
As in Eq.~\eqref{eq:tau-expand}, this relation is understood
in the distributional sense, after integration against a
smooth test function. If the integrand contains additional
factors such as $y^{a\epsilon}(1-x)^{b\epsilon}$, their
dependence on $\epsilon$ must be retained before performing
the endpoint expansion. The
dimensionally singular contributions associated with
$y\to1$ require a separate treatment and are not covered
by the expansion in Eq.~\eqref{eq:tau-epsilon-expand}.

We evaluate the remaining parameter integrals with
HyperInt~\cite{Panzer:2014caa} where applicable and perform the
transverse Fourier transform using the Gaussian integral in
Eq.~\eqref{eq:gaussian-vector-transform}. Before combining the
channels, we express the logarithms and polylogarithms in a
common basis. The asymptotic coefficients of the bare results
are collected in Appendix~\ref{app:coefficients}.

\section{RG evolution equations and subtraction}
\label{sec:subtraction}

The VR and RR contributions give the bare, unsubtracted NLO coefficient. We now combine soft subtraction, coupling renormalization, and operator renormalization in a common convention. The EOM relates the two-quark vector distribution to the twist-two derivative and the inverse moment of the three-parton correlator. We derive the corresponding evolution equation and evaluate the regulated Born contribution to the inverse moment, including its endpoint behavior.

\subsection{Soft subtraction}

For a TMD matrix element $H_B$, we define the soft-subtracted distribution as
\begin{equation}
 H_B^{\mathrm{sub}}(x_1,x_2,b_T)
 =\frac{H_B(x_1,x_2,b_T)}{\sqrt{\mathcal S_{\mathrm{LP},B}(b_T)}}.
 \label{eq:soft-subtraction-prescription}
\end{equation}
The leading-power soft function is given by
\begin{equation}
 \mathcal S_{\mathrm{LP},B}(b_T)
 =\frac1{N_c}\operatorname{Tr}\langle0|
 \mathcal L_l(b_\perp)\mathcal L_n^\dagger(b_\perp)
 \mathcal L_n(0)\mathcal L_l^\dagger(0)|0\rangle,
 \label{eq:soft-function}
\end{equation}
where the Wilson lines and rapidity regulator are chosen consistently with those in the collinear matrix element. Throughout this section, the subscripts $B$ and $R$ denote bare and UV-renormalized quantities, respectively.

For distributions involving transverse derivatives, we take the derivative before performing the soft subtraction:
\begin{equation}
 \widetilde f_B^{(1),\mathrm{sub}}(x,b_T)
 =-\frac{2}{M_A^2\sqrt{\mathcal S_{\mathrm{LP},B}(b_T)}}
 \frac{\partial\widetilde f_B(x,b_T)}{\partial b_T^2}.
 \label{eq:derivative-soft-order}
\end{equation}
This prescription also applies to $f^\perp$, $f_1$, and the three-parton projections. The transverse derivative acts on the unsubtracted TMD distribution only, not on the soft factor.

To express the results of Ref.~\cite{Luo:2019hmp} in our conventions, we use $\sqrt2\,p^+$ and $\sqrt2\,\tau$ for the plus momentum and exponential regulator parameter, respectively. We define $\nu=1/\tau$, so the rapidity scale in that reference is $\nu/\sqrt2$. The logarithms are then
\begin{equation}
 L_\nu=\ln\frac{\nu^2}{2\mu^2},\qquad
 L_x=\ln\frac{\mu^2}{2(xp^+)^2},\qquad
 L_b=\ln\frac{\mu^2b_T^2}{4}+2\gamma_E.
 \label{eq:log-definitions}
\end{equation}
The one-loop bare soft function then reads
\cite{Li:2016axz,Luo:2019hmp}
\begin{equation}
 \mathcal S_{\mathrm{LP},B}(b_T)
 =1+a_sC_F\left[
 \frac4{\epsilon^2}-\frac{4L_\nu}{\epsilon}
 -2L_b^2-4L_bL_\nu-\frac{\pi^2}{3}\right]+O(a_s^2).
 \label{eq:S}
\end{equation}

\subsection{RG evolution equations}

We write the evolution equations in terms of the TMD distributions defined in Sec.~\ref{sec:definitions}. The one-loop evolution equation for the three-parton distribution is~\cite{Rodini:2022wki,Liu:2024yee}\footnote{The factor of $2$ in the logarithm displayed here is absent from Eqs.~(60a) and (61a)--(61d) of Ref.~\cite{Liu:2024yee}. It follows from the normalization of the light-cone components and the exponential regulator parameter: those of Ref.~\cite{Liu:2024yee} differ from the corresponding quantities in Ref.~\cite{Luo:2019hmp} by $1/\sqrt2$.}
\begin{equation}
\begin{aligned}
 &\frac{\dd}{\dd\ln\mu^2}
 (\widetilde f_{F,R}^{\perp(1),\mathrm{sub}}
 -i\widetilde g_{F,R}^{\perp(1),\mathrm{sub}})(x_1,x_2,b_T)
\\
 =&\left[
 \frac{\alpha_sC_F}{2\pi}
 \ln\frac{\mu^2}{2[(x_1+x_2)p^+]^2}+\mathbb K_A\right]
 (\widetilde f_{F,R}^{\perp(1),\mathrm{sub}}
 -i\widetilde g_{F,R}^{\perp(1),\mathrm{sub}})(x_1,x_2,b_T)
 +O(\alpha_s^2).
\end{aligned}
 \label{eq:RG-sub}
\end{equation}
Here $\mathbb K_A$ is the one-loop evolution kernel acting on the momentum fractions at fixed $b_T$. Its explicit form and support regions are given in Ref.~\cite{Liu:2024yee}.

Taking the real inverse-fraction moment of this equation, we obtain
\begin{equation}
\begin{aligned}
 &\frac{\dd}{\dd\ln\mu^2}\operatorname{Re}
 \int_{-\infty}^{\infty}\frac{\dd x_2}{x_2-i0}
 (\widetilde f_{F,R}^{\perp(1),\mathrm{sub}}
 -i\widetilde g_{F,R}^{\perp(1),\mathrm{sub}})(x-x_2,x_2,b_T)
\\
 =&\frac{\alpha_sC_F}{2\pi}
 \left(L_x+\frac12\right)\operatorname{Re}
 \int_{-\infty}^{\infty}\frac{\dd x_2}{x_2-i0}
 (\widetilde f_{F,R}^{\perp(1),\mathrm{sub}}
 -i\widetilde g_{F,R}^{\perp(1),\mathrm{sub}})(x-x_2,x_2,b_T)
\\
 &+\frac{\alpha_s}{2\pi}
 \left(C_F-\frac{C_A}{2}\right)\operatorname{Re}
 \int_{-\infty}^{\infty}\frac{\dd x_2}{x_2-i0}\,
 \frac{x}{x_2}\ln\frac{x}{x-x_2-i0}
\\
 &\times
 (\widetilde f_{F,R}^{\perp(1),\mathrm{sub}}
 -i\widetilde g_{F,R}^{\perp(1),\mathrm{sub}})(x-x_2,x_2,b_T).
\end{aligned}
 \label{eq:evo-zero}
\end{equation}
The regulator must be retained when the integration approaches an endpoint.

The evolution equation for the twist-two derivative is
\begin{equation}
 \frac{\dd\widetilde f_{1,R}^{(1),\mathrm{sub}}(x,b_T)}
      {\dd\ln\mu^2}
 =\frac{\alpha_sC_F}{2\pi}\left(L_x+\frac32\right)
 \widetilde f_{1,R}^{(1),\mathrm{sub}}(x,b_T).
 \label{eq:evo-f1}
\end{equation}
This equation follows from the twist-two anomalous dimension in Ref.~\cite{Luo:2019hmp}, expressed in the light-cone and rapidity-scale conventions used here.

Combining Eqs.~\eqref{eq:evo-zero} and \eqref{eq:evo-f1} through the EOM relation~\eqref{eq:EOM-b}, we obtain
\begin{equation}
\begin{aligned}
 \frac{\dd\widetilde f_R^{\perp(1),\mathrm{sub}}(x,b_T)}
      {\dd\ln\mu^2}
 ={}&\frac{\alpha_sC_F}{2\pi}\left(L_x+\frac12\right)
 \widetilde f_R^{\perp(1),\mathrm{sub}}(x,b_T)
 +\frac{\alpha_sC_F}{2\pi x}
 \widetilde f_{1,R}^{(1),\mathrm{sub}}(x,b_T)
\\
 &-\frac{\alpha_s}{2\pi}\left(C_F-\frac{C_A}{2}\right)
 \operatorname{Re}\int_{-\infty}^{\infty}
 \frac{\dd x_2}{x_2-i0}\frac{x}{x_2}\ln\frac{x}{x-x_2-i0}
\\
 &\times
 (\widetilde f_{F,R}^{\perp(1),\mathrm{sub}}
 -i\widetilde g_{F,R}^{\perp(1),\mathrm{sub}})(x-x_2,x_2,b_T).
\end{aligned}
 \label{eq:evo}
\end{equation}
The evolution of the twist-three quark-quark distribution is therefore not autonomous: it mixes with both the twist-two distribution and the twist-three distribution defined by the quark-gluon-quark operator.

\subsection{Combined counterterms}

We use the $\overline{\mathrm{MS}}$ convention for coupling renormalization,
\begin{equation}
 \alpha_{s,0}=\left(\frac{\mu^2e^{\gamma_E}}{4\pi}\right)^\epsilon
 \alpha_s(\mu)
 \left[1-\frac{\beta_0a_s}{\epsilon}+O(a_s^2)\right],\qquad
 \beta_0=\frac{11}{3}C_A-\frac43T_Fn_f.
 \label{eq:beta0-color-factors}
\end{equation}
The one-loop operator-renormalization relation for the evolution kernel in Eq.~\eqref{eq:evo}, between the soft-subtracted bare and renormalized distributions, is
\begin{equation}
\begin{aligned}
 \widetilde f_B^{\perp(1),\mathrm{sub}}(x,b_T)
 ={}&\left\{1+a_sC_F\left[
 \frac2{\epsilon^2}+\frac{2L_x+1}{\epsilon}\right]\right\}
 \widetilde f_R^{\perp(1),\mathrm{sub}}(x,b_T)
\\
 &+\frac{2a_sC_F}{x\epsilon}
 \widetilde f_{1,R}^{(1),\mathrm{sub}}(x,b_T)
\\
 &-\frac{2a_s}{\epsilon}\left(C_F-\frac{C_A}{2}\right)
 \operatorname{Re}\int_{-\infty}^{\infty}
 \frac{\dd x_2}{x_2-i0}\frac{x}{x_2}\ln\frac{x}{x-x_2-i0}
\\
 &\times
 (\widetilde f_{F,R}^{\perp(1),\mathrm{sub}}
 -i\widetilde g_{F,R}^{\perp(1),\mathrm{sub}})(x-x_2,x_2,b_T).
\end{aligned}
 \label{eq:operator-counterterm}
\end{equation}
Solving for the renormalized distribution gives the corresponding additive counterterms with opposite signs. The diagonal double pole is fixed by the explicit $\mu$ dependence of $L_x$ and by $\dd a_s/\dd\ln\mu^2=-\epsilon a_s+O(a_s^2)$.

Combining the soft subtraction, coupling renormalization, and operator renormalization in Eqs.~\eqref{eq:S}, \eqref{eq:beta0-color-factors}, and \eqref{eq:operator-counterterm}, respectively, gives
\begin{equation}
\begin{aligned}
 \left.\widetilde f_R^{\perp(1),\mathrm{sub}}(x,b_T)
 \right|_{O(\alpha_s^2)}
 ={}&\left.\widetilde f_B^{\perp(1)}(x,b_T)
 \right|_{O(\alpha_s^2)}\\
 &-\frac{\alpha_s}{4\pi}
 \Bigg[\frac{4C_F}{\epsilon^2}
 +\frac{\beta_0+C_F(2L_x+1-2L_\nu)}{\epsilon}
 \\
 &-C_F\left(L_b^2+2L_bL_\nu+\frac{\pi^2}{6}\right)
 \Bigg]
 \left.\widetilde f_R^{\perp(1),\mathrm{sub}}(x,b_T)
 \right|_{O(\alpha_s)}\\
 &-\frac{\alpha_sC_F}{2\pi x\epsilon}
 \left.\widetilde f_{1,R}^{(1),\mathrm{sub}}(x,b_T)
 \right|_{O(\alpha_s)}\\
 &+\frac{\alpha_s}{2\pi\epsilon}
 \left(C_F-\frac{C_A}{2}\right)
 \operatorname{Re}\int_{-\infty}^{\infty}
 \frac{\dd x_2}{x_2-i0}\frac{x}{x_2}
 \ln\frac{x}{x-x_2-i0}\\
 &\times
 \left.(\widetilde f_{F,R}^{\perp(1),\mathrm{sub}}
 -i\widetilde g_{F,R}^{\perp(1),\mathrm{sub}})
 (x-x_2,x_2,b_T)\right|_{O(\alpha_s)}.
\end{aligned}
\label{eq:combined-subtraction}
\end{equation}
The first term on the right-hand side is the bare, unsubtracted NLO coefficient. The lower-order distributions in the subtraction terms must retain the exponential regulator and the required $\epsilon$ dependence. The diagonal double pole requires the two-quark LO result through $O(\epsilon^2)$, while the simple-pole mixing terms require the twist-two and three-parton inputs through $O(\epsilon)$. The coefficient $4C_F/\epsilon^2$ receives $2C_F/\epsilon^2$ from soft subtraction and another $2C_F/\epsilon^2$ from operator renormalization. Coupling renormalization contributes $-\beta_0a_s/\epsilon$ times the LO result.

\subsection{Lower-order inputs and the regulated Born moment}

\begin{figure}[htbp]
 \centering
 \includegraphics[width=\textwidth]{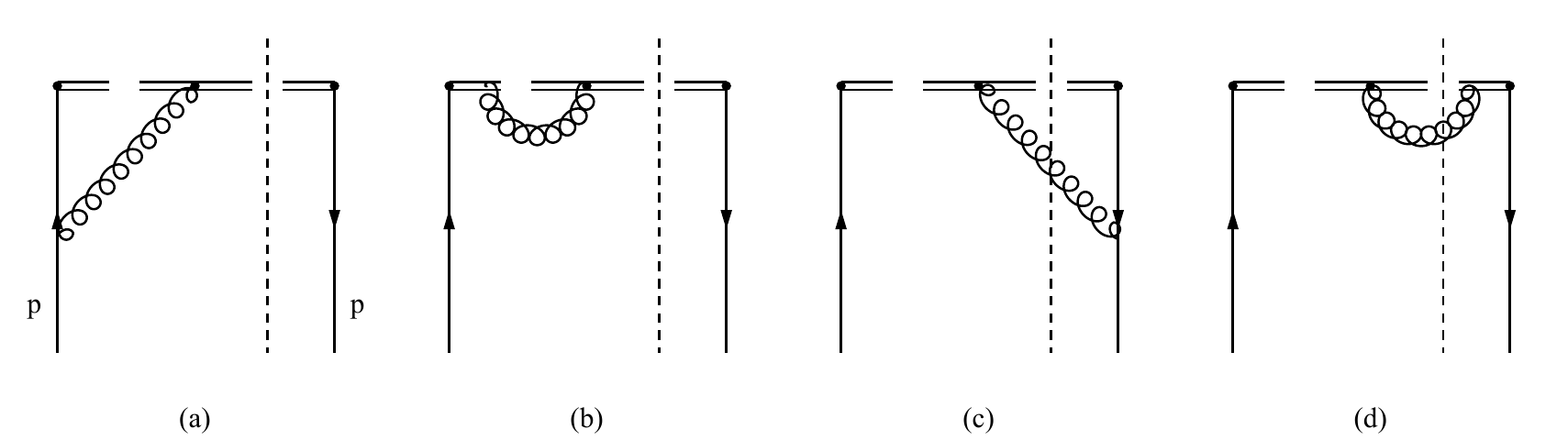}
 \caption{Born attachments in the three-parton correlator. Filled
  dots denote the two quark-operator endpoints and the
  field-strength insertion.}
 \label{fig:threeparton_born}
\end{figure}

The twist-two derivative input is taken from the quark matrix element in Ref.~\cite{Luo:2019hmp}, using the Fourier-transform, derivative, and regulator conventions specified above. We calculate the three-parton Born contribution from the diagrams in Fig.~\ref{fig:threeparton_born}.
In four dimensions, the projector in Eq.~\eqref{eq:qgq-trace} can be written as
\begin{equation}
 (g_\perp^{\mu\nu}+i\epsilon_\perp^{\mu\nu}\gamma_5)\gamma^+
 =\gamma_\perp^\mu\gamma_\perp^\nu\gamma^+.
 \label{eq:projector}
\end{equation}
For the calculation in $d$ dimensions, we continue the Clifford product on the right-hand side to the full $d_T=2-2\epsilon$ transverse space. This prescription defines the transverse Dirac algebra without introducing a two-dimensional Levi-Civita tensor in noninteger dimensions. The resulting $O(\epsilon)$ term in the Born numerator must be retained because it multiplies a simple UV pole.

For a quark target, the Born contribution has support at $x_1=1$ and $x_2=x_3-1$. With $t=1-x_3=-x_2>0$, the cut gluon momentum $r$ is
\begin{equation}
 r^+=tp^+,\qquad r^-=\frac{k_{3T}^2}{2tp^+}.
 \label{eq:born-support}
\end{equation}
In the EOM convolution, $x_3=x$ and thus $t=1-x$. The scalar Born combination is real:
\begin{equation}
\begin{aligned}
 &\left.(\widetilde f_{F,R}^{\perp(1),\mathrm{sub}}
 -i\widetilde g_{F,R}^{\perp(1),\mathrm{sub}})
 (x-x_2,x_2,b_T)\right|_{O(\alpha_s)}
\\
 =&-\frac{\alpha_sC_F}{\pi M_A^2b_T^2x}
 [1-\epsilon(1-x)]\,e^{-b_0\tau p^+(1-x)}
 e^{\gamma_E\epsilon}\left(\frac{\mu^2b_T^2}{4}\right)^\epsilon
\\
 &\times\left[
 \Gamma(1-\epsilon)
 -\Gamma\left(1-\epsilon,\frac{b_T^2p^+(1-x)}{2b_0\tau}\right)
 \right]\delta(1-x+x_2).
\end{aligned}
 \label{eq:qgq-LO}
\end{equation}
At finite $\tau$, the delta function fixes $x_2=x-1<0$ and $x-x_2=1$. We can therefore evaluate the inverse-fraction convolution with its causal prescription before taking the endpoint limit:
\begin{equation}
\begin{aligned}
 &\operatorname{Re}\int_{-\infty}^{\infty}
 \frac{\dd x_2}{x_2-i0}\frac{x}{x_2}\ln\frac{x}{x-x_2-i0}\left.(\widetilde f_{F,R}^{\perp(1),\mathrm{sub}}
 -i\widetilde g_{F,R}^{\perp(1),\mathrm{sub}})
 (x-x_2,x_2,b_T)\right|_{O(\alpha_s)}
\\
 =&-\frac{\alpha_sC_F}{\pi M_A^2b_T^2}
 [1-\epsilon(1-x)]\frac{\ln x}{(1-x)^2}\,
 e^{-b_0\tau p^+(1-x)}
\\
 &\times e^{\gamma_E\epsilon}
 \left(\frac{\mu^2b_T^2}{4}\right)^\epsilon
 \left[\Gamma(1-\epsilon)
 -\Gamma\left(1-\epsilon,\frac{b_T^2p^+(1-x)}{2b_0\tau}\right)
 \right],\qquad 0<x<1.
\end{aligned}
 \label{eq:born-log-moment}
\end{equation}
The limit $x\to1$ remains singular, since $-\ln x/(1-x)^2\sim1/(1-x)$. We must therefore retain the regulator until the endpoint contribution has been extracted. At fixed $\epsilon$, the small-$\tau$ asymptotics are given by the distributional identity
\begin{equation}
\begin{aligned}
 &\frac1t\left[\Gamma(1-\epsilon)
 -\Gamma\left(1-\epsilon,\frac{b_T^2p^+t}{2b_0\tau}\right)\right]
\\
 =&\Gamma(1-\epsilon)\left\{
 \left[\frac1t\right]_+
 +\left[\ln\frac{b_T^2p^+}{2b_0\tau}
       -\psi(1-\epsilon)\right]\delta(t)\right\}
 +O(\tau).
\end{aligned}
 \label{eq:gamma-endpoint}
\end{equation}
Here $\psi$ is the digamma function. Expanding asymptotically in $\epsilon$ then gives the lower-order coefficients used below.

\subsection{Asymptotic coefficients and residual pole}
\label{sec:asymptotic-subtraction}

We use the bare coefficients $V_j$ and $R_j$ from Appendix~\ref{app:coefficients}. With the common vector normalization shown explicitly, the VR and RR contributions sum to
\begin{equation}
 \frac{\alpha_s^2}{8\pi^2b_T^2M_A^2}
 \sum_{j=-2}^0\epsilon^j(2V_j+R_j).
 \label{eq:nlo-normalization}
\end{equation}
The lower-order inputs required for the subtraction are
\begin{align}\label{eq:lower-source-coefficients}
 \left.\widetilde f_R^{\perp(1),\mathrm{sub}}(x,b_T)
 \right|_{O(\alpha_s)}
=&\frac{\alpha_sC_F}{\pi M_A^2b_T^2}
 \Bigg\{\left[1+\epsilon L_b
 +\frac{\epsilon^2}{2}\bigl(L_b^2+\zeta(2)\bigr)\right]
 \left[\left(\frac1{1-x}\right)_+-1+L_\tau\delta(1-x)\right]
 \nonumber\\
 &\hspace{-2cm}+\epsilon[1+\zeta(2)\delta(1-x)]
 +\epsilon^2\bigl[L_b[1+\zeta(2)\delta(1-x)]
 +\zeta(3)\delta(1-x)\bigr]\Bigg\}
 +O(\epsilon^3),\\
 \left.\widetilde f_{1,R}^{(1),\mathrm{sub}}(x,b_T)
 \right|_{O(\alpha_s)}
=&\frac{\alpha_sC_F}{\pi M_A^2b_T^2}
 \Bigg\{(1+\epsilon L_b)
 \left[(1+x^2)\left(\frac1{1-x}\right)_+
       +2L_\tau\delta(1-x)\right]
 \nonumber\\
 &\hspace{-2cm}+\epsilon[-(1-x)+2\zeta(2)\delta(1-x)]\Bigg\}
 +O(\epsilon^2).
\end{align}
The logarithmic Born moment in Eq.~\eqref{eq:born-log-moment} expands asymptotically as
\begin{equation}
\begin{aligned}
 &\operatorname{Re}\int_{-\infty}^{\infty}
 \frac{\dd x_2}{x_2-i0}\frac{x}{x_2}\ln\frac{x}{x-x_2-i0}
 \left.(\widetilde f_{F,R}^{\perp(1),\mathrm{sub}}
 -i\widetilde g_{F,R}^{\perp(1),\mathrm{sub}})
 (x-x_2,x_2,b_T)\right|_{O(\alpha_s)}
\\
 =&-\frac{\alpha_sC_F}{\pi M_A^2b_T^2}
 \Bigg\{(1+\epsilon L_b)
 \left[-\left(\frac1{1-x}\right)_+-L_\tau\delta(1-x)
       +\frac{\ln x+1-x}{(1-x)^2}\right]
 \\
 &-\epsilon\left[\zeta(2)\delta(1-x)
       +\frac{\ln x}{1-x}\right]\Bigg\}+O(\epsilon^2).
\end{aligned}
 \label{eq:born-moment-expanded}
\end{equation}

Applying the subtraction formula in Eq.~\eqref{eq:combined-subtraction}, we write the result as
\begin{equation}
 \left.\widetilde f_R^{\perp(1),\mathrm{sub}}(x,b_T)
 \right|_{O(\alpha_s^2)}
 =\frac{\alpha_s^2}{8\pi^2b_T^2M_A^2}
 \sum_{j=-2}^0\epsilon^jC_j.
 \label{eq:subtracted-vector-series}
\end{equation}
Substitution of the lower-order distributions gives
\begin{align}\label{eq:subtracted}
 C_{-2}=&2V_{-2}+R_{-2}
 -8C_F^2\left[\left(\frac1{1-x}\right)_+-1
                    +L_\tau\delta(1-x)\right],\\
 C_{-1}=&2V_{-1}+R_{-1}
 \nonumber\\
 &-2C_F\bigl[\beta_0+C_F(4L_b+2L_x+1-2L_\nu)\bigr]
 \left[\left(\frac1{1-x}\right)_+-1+L_\tau\delta(1-x)\right]
 \nonumber\\
 &-8C_F^2[1+\zeta(2)\delta(1-x)]
 -\frac{4C_F^2}{x}
 \left[(1+x^2)\left(\frac1{1-x}\right)_++2L_\tau\delta(1-x)\right]
 \nonumber\\
 &-4C_F\left(C_F-\frac{C_A}{2}\right)
 \left[-\left(\frac1{1-x}\right)_+-L_\tau\delta(1-x)
       +\frac{\ln x+1-x}{(1-x)^2}\right],\\
 C_0=&2V_0+R_0
 \nonumber\\
 &-2C_F\Bigl\{\beta_0L_b
 +C_F\bigl[L_b^2+(2L_x+1-4L_\nu)L_b+\zeta(2)\bigr]\Bigr\}
 \left[\left(\frac1{1-x}\right)_+-1+L_\tau\delta(1-x)\right]
 \nonumber\\
 &-2C_F\bigl[\beta_0+C_F(4L_b+2L_x+1-2L_\nu)\bigr]
       [1+\zeta(2)\delta(1-x)]
 -8C_F^2\zeta(3)\delta(1-x)
 \nonumber\\
 &-\frac{4C_F^2}{x}\Bigg\{
 L_b\left[(1+x^2)\left(\frac1{1-x}\right)_+
          +2L_\tau\delta(1-x)\right]
 -(1-x)+2\zeta(2)\delta(1-x)\Bigg\}
 \nonumber\\
 &-4C_F\left(C_F-\frac{C_A}{2}\right)
 \Bigg\{L_b\left[-\left(\frac1{1-x}\right)_+
 -L_\tau\delta(1-x)+\frac{\ln x+1-x}{(1-x)^2}\right]
 \nonumber\\
 &-\zeta(2)\delta(1-x)-\frac{\ln x}{1-x}\Bigg\}.
\end{align}

Using $x[1/(1-x)]_+=[1/(1-x)]_+-1$ and the bare coefficients in Appendix~\ref{app:coefficients}, we obtain
\begin{equation}
 2V_{-2}+R_{-2}
 =8C_F^2\left[\left(\frac1{1-x}\right)_+-1
                   +L_\tau\delta(1-x)\right]
 +2C_AC_F\delta(1-x).
\end{equation}
It follows that
\begin{equation}
C_{-2}=2C_AC_F\delta(1-x).
 \label{eq:residual-double-pole}
\end{equation}
The double pole proportional to $2C_AC_F\delta(1-x)$ remains after the counterterms included above have been applied. It is therefore an uncanceled infrared pole within the present subtraction prescription.

\section{Discussion and conclusions}
\label{sec:conclusions}

We have calculated the unpolarized twist-three TMD PDF $k_\perp^\mu f^\perp(x,k_T)$ through $O(\alpha_s^2)$, which gives the NLO correction to its leading nonzero contribution. We use the exponential regulator for rapidity divergences and dimensional regularization for UV and infrared divergences. The real-virtual and double-real contributions are evaluated in impact-parameter space and presented as asymptotic expansions in $\tau$ and $\epsilon$.

Using the QCD equation of motion together with the known evolution equations for twist-two and twist-three TMD distributions, we derive the one-loop RG evolution equation for $k_\perp^\mu f^\perp$. Unlike twist-two TMD evolution, the evolution of this two-parton twist-three distribution mixes with both the twist-two quark distribution and the twist-three quark-gluon-quark distributions. The EOM thus connects the renormalization of the two-parton and three-parton TMD distributions.

We use this RG evolution equation to construct the subtraction terms for the NLO calculation. After soft subtraction, coupling renormalization, and operator renormalization are combined, a residual double pole remains at $x=1$. Its infrared origin and its relation to the special rapidity divergence in the zeroth moment of the three-parton distribution require further study. These divergences must be understood to establish the matching of twist-three TMD distributions onto collinear distributions.

The matching relation between twist-three TMD PDFs and collinear PDFs has not yet been established, so we do not calculate the corresponding matching coefficients here. Establishing this relation requires a consistent treatment of the remaining divergences and is left for future work.

This calculation provides ingredients for testing twist-three TMD factorization at higher orders and for studying the renormalization and rapidity subtraction of twist-three TMD distributions. Extending the calculation to other twist-three distributions and establishing their perturbative matching are necessary steps toward more precise predictions for subleading-power observables at small transverse momentum.

\section{Acknowledgments}

We thank Xiao-Peng Chai for many useful discussion. This work is supported by the National Natural Science Foundation of China (Nos.~12565013) and the Jiangxi Provincial Natural Science Foundation (Grant No.~20242BAB20034).

\clearpage
\appendix
\raggedbottom
\section{Bare asymptotic coefficients}
\label{app:coefficients}

This appendix presents the bare real-virtual and double-real
coefficients used in Sec.~\ref{sec:subtraction}. The bare
result at $O(\alpha_s^2)$ is expressed as
\begin{align}
 \widetilde f_B^{\perp(1)}(x,b_T)
 \Big\vert_{O(\alpha_s^2)} =& \frac{\alpha_s^2}{8\pi^2b_T^2M_A^2}
 \sum_{j=-2}^0\epsilon^j(2V_j+R_j).
 \label{eq:nlo-bare}
\end{align}
For convenience, we introduce the variable $t=1-x$ and define
\begin{equation}
 P_n(t)=\left[\frac{\ln^n t}{t}\right]_+,\qquad n=0,1,2.
 \label{eq:appendix-plus}
\end{equation}
The logarithms $L_b$ and $L_\tau$ are defined in
Eqs.~\eqref{eq:log-definitions} and~\eqref{eq:lo-rapidity-logarithm},
respectively. All coefficients are given in the
$\overline{\mathrm{MS}}$ coupling normalization.

For $j=-2,-1,0$, we write the coefficients of the asymptotic expansion in $\epsilon$ as
\begin{equation}
\begin{aligned}
 V_j&=\frac{N_c^2-1}{N_c^2}
 \left[h^V_{j,0}\delta(t)+\sum_{n=0}^{2}h^V_{j,n+1}P_n(t)
       +h^V_{j,4}\right],\\
 R_j&=\frac{N_c^2-1}{N_c^2}
 \left[h^R_{j,0}\delta(t)+\sum_{n=0}^{2}h^R_{j,n+1}P_n(t)
       +h^R_{j,4}\right].
\end{aligned}
\label{eq:bare-coefficient-decomposition}
\end{equation}
Only the nonzero coefficients $h^V_{j,k}$ and $h^R_{j,k}$ are listed.

\subsection{Real-virtual coefficients}

\paragraph{Double-pole coefficient.}
\begin{align}
 h^V_{-2,0}=&\frac{N_c^2}{2}(1-2L_\tau),
 \label{eq:hV-m2-0}\\
 h^V_{-2,1}=&N_c^2(t-1).
 \label{eq:hV-m2-1}
\end{align}

\paragraph{Single-pole coefficient.}
\begin{align}\label{eq:hV-m1}
 h^V_{-1,0}=&\frac{1}{12}\Big\{
 N_c^2[ -24L_\tau L_b
       +12L_b+15-2\pi^2]-3\Big\},\\
 h^V_{-1,1}=&\frac{1}{2(t-1)t}\Big\{
 2N_c^2(t-1)^2t[2L_b+\ln(1-t)]\nonumber\\
 & -(t-1)(2t^2-2t+1)\ln(1-t)\nonumber\\
 & +N_c^2t[-2t^2+2t-1]+t\Big\}.
\end{align}

\paragraph{Finite coefficient.}
\begin{align}\label{eq:hV-0}
 h^V_{0,0}=&\frac{1}{12}\Big\{
 -24N_c^2L_\tau L_b^2
 +2\pi^2N_c^2L_\tau\nonumber\\
 & +12N_c^2L_b^2+(30-4\pi^2)N_c^2L_b-6L_b\nonumber\\
 & +N_c^2[30+\pi^2-60\zeta(3)]-12\Big\},\\
 h^V_{0,1}=&\frac{1}{12(t-1)t}\Big\{
 24N_c^2(t-1)^2tL_b[L_b+\ln(1-t)]\nonumber\\
 & -12L_b(t-1)(2t^2-2t+1)\ln(1-t)\nonumber\\
 & +12N_c^2L_bt[-2t^2+2t-1]+12L_bt\nonumber\\
 & +6(2-N_c^2)(t-1)t^2\ln(1-t)\nonumber\\
 & +6(t-1)[2N_c^2(t-1)t+2t^2-2t+1]\operatorname{Li}_2(t)\nonumber\\
 & -N_c^2t[2\pi^2(t-1)^2+6t^2-15t+15]\nonumber\\
 & -3t(t+1)(2t-3)\Big\},\\
 h^V_{0,2}=&\frac{1}{2(t-1)t}\Big\{
 (t-1)[2N_c^2(t-1)t-(2t^2-2t+1)]\ln(1-t)\nonumber\\
 & -N_c^2t(t^2-t+1)+t\Big\}.
\end{align}

\subsection{Double-real coefficients}

\paragraph{Double-pole coefficient.}
\begin{align}
 h^R_{-2,0}=&2(2N_c^2-1)L_\tau,
 \label{eq:hR-m2-0}\\
 h^R_{-2,1}=&-2(2N_c^2-1)(t-1).
 \label{eq:hR-m2-1}
\end{align}

\paragraph{Single-pole coefficient.}
\begin{align}\label{eq:hR-m1}
 h^R_{-1,0}=&\frac{1}{3}\Big\{
 -6(N_c^2-1)L_\tau^2+12(2N_c^2-1)L_\tau L_b\nonumber\\
 & +(11N_c^2-2N_cn_f)L_\tau+\pi^2(3N_c^2-2)\Big\},\\
 h^R_{-1,1}=&\frac{1}{3(t-1)^2}\Big\{
 3(N_c^2-1)L_\tau(t-1)(3t^2-6t+4)\nonumber\\
 & -12(2N_c^2-1)L_b(t-1)^3\nonumber\\
 & -3(N_c^2-1)(t-2)(t-1)t\ln(1-t)\nonumber\\
 & -3N_c(t-1)^2t\ln(1-t)+2N_cn_f(t-1)^3\nonumber\\
 & -N_c^2(t-1)(2t^2-10t+11)\nonumber\\
 & -N_ct^2(4t^2-9t+6)-3(t-2)(t-1)t\Big\},\\
 h^R_{-1,2}=&\frac{(N_c^2-1)(3t^2-6t+4)}{t-1}.
\end{align}

\paragraph{Finite coefficient.}
\begin{align}\label{eq:hR-0}
 h^R_{0,0}=&\frac{1}{9}\Big\{
 -36(N_c^2-1)L_\tau^2L_b
 +36(2N_c^2-1)L_\tau L_b^2\nonumber\\
 & +(66N_c^2-12N_cn_f)L_\tau L_b\nonumber\\
 & +[(67-9\pi^2)N_c^2-10N_cn_f+3\pi^2]L_\tau\nonumber\\
 & +6\pi^2(3N_c^2-2)L_b
 +18(6N_c^2-1)\zeta(3)\nonumber\\
 & +\pi^2(11N_c^2-2N_cn_f)\Big\},\\
 h^R_{0,1}=&\frac{1}{18(t-1)^2t}\Big\{
 36(N_c^2-1)L_\tau L_b(t-1)t(3t^2-6t+4)\nonumber\\
 & -18(N_c^2-1)L_\tau(t-1)t^2(3t-2)\nonumber\\
 &-72(2N_c^2-1)L_b^2(t-1)^3t\nonumber\\
 & -36(N_c^2-1)L_b(t-2)(t-1)t^2\ln(1-t)\nonumber\\
 & -36N_cL_b(t-1)^2t^2\ln(1-t)+24N_cn_fL_b(t-1)^3t\nonumber\\
 & -12N_c^2L_b(t-1)t(2t^2-10t+11)\nonumber\\
 & -12N_cL_bt^3(4t^2-9t+6)-36L_b(t-2)(t-1)t^2\nonumber\\
 & -9(t-1)^2[2N_c^2(t-1)t+N_ct^2+1]\ln^2(1-t)\nonumber\\
 & +12N_cn_f(t-1)^3t\ln(1-t)\nonumber\\
 & -3N_c^2(t-1)t(22t^2-29t+19)\ln(1-t)\nonumber\\
 & -6N_c(t-1)t^2(8t^2-13t-1)\ln(1-t)\nonumber\\
 & +9(t-1)^2t(4t+1)\ln(1-t)\nonumber\\
 & -18(t-1)t[N_c^2(t^2-2t+2)+N_c(t-1)t\nonumber\\
 &+3t^2-6t+2]\operatorname{Li}_2(t)\nonumber\\
 & +4N_cn_f(t-1)t(5t^2-7t+5)\nonumber\\
 & +2N_c^2(t-1)t[6\pi^2t^2-31t^2-12\pi^2t\nonumber\\
 &+101t+9\pi^2-67]\nonumber\\
 & +2N_ct^3(32t^2-33t-3)\nonumber\\
 & +3(t-1)t(-48t^2+\pi^2t-2\pi^2)\Big\},\\
 h^R_{0,2}=&\frac{N_c^2-1}{t-1}
 \left[2L_b(3t^2-6t+4)-t(3t-2)\right].
\end{align}

\providecommand{\href}[2]{#2}\begingroup\raggedright\endgroup

\end{document}